# Salary expectations in academia: a large-scale study of gender differences

**Marek Kwiek[1] · Wojciech Roszka[1,2]**

## Abstract

In this examination of gender differences in financial expectations in academia, we used survey data ($N = 10,788$ scientists and scholars, 18 academic disciplines) integrated with individual-level bibliometric and demographic data from Scopus. We studied what Polish scientists and scholars with various demographic characteristics, academic attitudes, and bibliometric profiles considered their expected salary, or the most appropriate salary for their current position. Top salary-expectation academics were defined as the upper 10% of scientists and scholars in terms of their self-reported expected salary. Our results show that gender differences are much weaker than expected: Women generally tend to have almost equal expected salaries compared to men across age groups, academic positions, and disciplines. Although men are 56% overrepresented in the top salary-expectation group, their financial expectations are similar to those of women. Among top expected-salary academics, the median expected salary for men is only 5% higher than the median expected salary for women. Across all STEM disciplines combined, men on average expect salaries 19% higher than women (in non-STEM 15%, and in MED only 11%). Strongly research-oriented men expect higher median salaries than strongly research-oriented women; male top performers (the upper 10%) expect higher salaries than female top performers; and male internationalists in research expect higher salaries than female internationalists. Finally, as quantile regression shows, salary expectations in science are not homogeneous: academic position and gender dominate in the lower quantiles of distribution while internationalization, motivation and family capital are important in the higher quantiles.

✉ Marek Kwiek
kwiekm@amu.edu.pl

Wojciech Roszka
wojciech.roszka@ue.poznan.pl

[1] Center for Public Policy Studies, Adam Mickiewicz University, Poznan, Poland

[2] Poznan University of Economics and Business, Poznan, Poland

## Introduction

This research focuses on financial expectations in academia based on a Polish survey dataset ($N = 10,788$ scientists and scholars, 18 academic disciplines) integrated with bibliometric and demographic data from Scopus: what male and female scientists, of different biological ages, positions, and bibliometric profiles, and embedded in different disciplines, consider an appropriate academic salary for them (which we term their expected salary; its online preprint was published on an OSF preprint server as Kwiek & Roszka, 2025a). As academic salaries in Poland are relatively low, and lower than salaries for other professionals, all expected salaries indicated in the survey are higher than actual salaries received. The underfunding of the academic profession has been a permanent feature of the Polish academia in the past three decades, similarly to other major European higher education systems.

An increasing research interest in academic salaries originates from growing uncertainty about the employment status, working conditions, and remuneration of academics in higher education systems (Civera et al., 2024). Access to tenure-track and tenured positions is being curtailed, and contract work in academia is ever more widespread, leading to financial insecurity (Cruz-Castro & Sanz-Menéndes, 2010; O’Meara et al., 2016).

The reward structure in science consists of two components: the priority system and remuneration (Stephan, 2010). The priority system encourages the production and sharing of knowledge: Scientists are motivated to do research by a desire to establish “priority of discovery”. Academic salaries are always relative: They are relative not only to salaries received by other professionals and by the scientific workforce in industry and business sectors, but also to salaries received in other university departments (Toutkoushian & Paulsen, 2016).

Relative salaries and the pecuniary/non-pecuniary mix of opportunities determine who does academic science and who does not. Salaries are also among the principal factors listed in the “academic departure literature” (e.g., O’Meara et al., 2016). Some qualified individuals never come to science after graduation or after earning a doctorate; others come and stay—but finally, for a number of widely studied personal and institutional reasons, they leave (Kwiek & Szymula, 2025). To be attractive, academic workplaces need to offer attractive salaries to faculty with a “taste for science” (Roach & Sauermann, 2010) and to meet faculty work expectations (O’Meara et al., 2016). Academic workplaces need to offer a good balance between “non-pecuniary advantages” and “pecuniary disadvantages” (Ward & Sloan, 2000).

In this study, we use integrated data from two heterogeneous sources: a survey database (a survey sent to 65,300 Polish scientists and scholars, 13,694 returned surveys, including 10,788 returned surveys used in this research) and a bibliometric database (Scopus). In addition, we have data from the analysis of raw metadata from Scopus, in line with the broader idea of ‘enriched asking’ (Salganik, 2018), whereby survey data at the micro-level of each observation are integrated with data from other sources.

In our study, the survey was linkable by design, following the trend of linking administrative with survey data (Das & Emery, 2023). Survey data, inherently tabular in their nature, became linked data—linkable to Scopus micro-level data through persistent identifiers. Knowing the extent of the micro-data in advance, we lessened the burden on respondents regarding selected variables (such as e.g., publishing productivity, research teams, and international collaboration).

Linking surveys to (structured) big data sources enables estimates that would be impossible with either data source individually (Salganik, 2018), and it allows social scientists to answer questions that have so far been out of reach (Das & Emery, 2023; Kwiek et al., 2024). Linking the individual-level datasets is conducted through a unique Scopus identifier (Scopus Author ID) so that the correct record in our survey dataset is matched with the correct record in our Scopus dataset. The availability of such an integrated heterogeneous dataset is rare, given the problem of proper record linkage. The deterministic link between the two data sources is the common individual identifier of the scientist (on the record linkage of non-homogeneous data sources, see Olson, 1999; Sakshaug & Keuter, 2012; on combining data sources, see Wallgren & Wallgren, 2014). For each individual who completed the survey, we have a full publication and citation portfolio from the beginning of their academic career to 2023. Thus, some of the variables describing each observation come from the survey and some from the bibliometric study.

Top salary-expectation academics are defined here as the upper 10% of scientists and scholars in terms of the self-reported most appropriate salary for their own academic rank. Scientists were ranked from top to bottom separately within academic ranks and disciplines, and the upper 10% were selected in each rank–discipline cell. We examine financial expectations and gender by age, academic position, research productivity and orientation, and discipline. Finally, we explore major predictors of expected salaries using multidimensional quantile regression approach.

## Theoretical outline

### Existing models of faculty pay

The foundations to studying academic salaries come from the economics of science (Stephan, 2010) and the economics of higher education (Toutkoushian & Paulsen, 2016), with inspirations rooted in economic theories of incentives (Laffont & Martimort, 2002) and compensation and organizational performance and agency theories (Gomez-Mejia & Balkin, 1992; Gomez-Mejia et al., 2010).

Universities can have more open (as in the USA) or closed (as in continental Europe) salary systems, with major European countries employing academic scientists as civil servants paid largely based on national fixed-salary systems, with ever more various forms of merit pay. Universities in the USA, with high and negotiable salaries for research stars, have been a magnet for highly productive European scientists. Across Europe, scientists receive similar pay regardless of their research performance (Civera et al., 2024; Kwiek, 2018)—which is not the case in the USA, as numerous studies in economics and accounting show (Asthana & Balsam, 2017; O’Keefe & Wang, 2013; Samaniego et al., 2023).

Economics of higher education shows academic compensation to be influenced by various factors related to the demand for higher education services and the supply of qualified individuals for faculty positions (Toutkoushian & Paulsen, 2016, p. 324). Academics can have various levels of acquired human capital and endowed human capital, and human capital influences productivity. Productivity—in teaching, research, and public service—in turn influences pay (Toutkoushian & Paulsen, 2016, p. 351). Accordingly, “human capital theory would thus predict that faculty with more acquired and endowed human capital would, on average, have higher salaries than other faculty” (Toutkoushian & Paulsen, 2016, p. 353).

Economic models of academic salary determination have been predominantly based on human capital theory. However, in a competing prestige model of salary determination (Melguizo & Strober, 2007), academic salaries are viewed as returns to the generation of prestige for institutions. While human capital salary models focus on individuals’ research, teaching, and public service productivity, a prestige model focuses only on specific productivity types: productivity through top publications, prestigious research grants, and honorific awards.

Both human capital and prestige models of faculty pay highlight that higher productivity should lead to higher academic incomes. However, the idea of prestige maximization by individual scientists for their institutions seems to better capture the current dynamics of global academic publishing, as testified by studies on the impact of publications in top journals on base salaries in economics, accounting, and other fields (e.g., O’Keefe & Wang, 2013; Sen et al., 2014; and Asthana & Balsam, 2017). Highly productive academics in terms of top journal publications, books in top publishing houses, and prestigious research grant acquisitions are rewarded by their institutions, directly and indirectly, with higher salaries (Melguizo & Strober, 2007).

## Literature: the emergent picture

Two themes related to faculty pay are widely discussed by researchers: (1) *Research productivity and faculty pay*: Do more publications (in terms of quantity and quality) increase academic salaries? And (2) *The gender pay gap*: Are women in academic sciences consistently underpaid compared with men?

A consistent picture emerges from recent studies on academic salaries: Research performance tends to increase salaries, with notable variations. For full-time political science faculty in the USA, journal publications are reported to increase salaries among women, but not men; and a significant gender pay gap is found at the associate professor level (Claypool et al., 2017). Cumulative research productivity (lifetime output) was found to be more strongly related to compensation for men than for women in STEM (science, technology, engineering, and mathematics) fields in the USA; however, these effects did not hold in social and behavioral sciences (Samaniego et al., 2023). Gender salary differences were found to be statistically significant and large enough in magnitude to have practical implications for young professors in U.S. economic departments (Bian et al., 2024).

In economics, each publication in a top 10 journal (such as *American Economic Review* or *Econometrica*) is reported to have a positive and significant effect on annual base salary of $2053, with no significant differences in the impact on base salaries between men and women (O’Keefe & Wang, 2013). Similarly, panel data evidence from universities in Ontario show how they reward high-quality research productivity: A top journal publication is significantly associated with a 1–3% increase in annual salary (Sen et al., 2014).

Also, the frequency of highly cited papers is reported to be a strong predictor of pay in economics, mathematics, and marketing departments in the USA; however, pay in economics is much more strongly linked to publication success, with this pattern holding within and across departments (Ransom et al., 2022). Accounting faculty in the USA are also rewarded for publishing, with the average financial reward increasing with journal quality (Asthana & Balsam, 2017). The increase in annual salary for a top-tier publication is estimated at $5609, with the increase varying across ranks, the highest being observed for assistant professors. The payoff for a top publication is increasing over time, while that for lower tier publications is decreasing (Asthana & Balsam, 2017).

The gender salary gap for U.S. full professors in science and engineering (S&E) fields was found to be increasing over time in institutions with a lower emphasis on SE, and decreasing in those with the greatest emphasis on S&E (Johnson & Taylor, 2019). An analysis of a U.S. survey dataset showed that men in female-dominated disciplines earned significantly more money than women, and women in male-dominated disciplines earned significantly more money than men, with negotiable salaries being a significant contributor to higher pay (Buckman & Jackson, 2021; for a comprehensive overview of women in science, see Sugimoto & Larivière, 2023).

In a study of institutional factors, the gender pay gap in U.S. departments of economics was found to be increasing with rank, and productivity was an important determinant of wages; however, productivity explained little of the gap (Kim et al., 2023). Generally, in the U.S. context, “women are paid less than men at every level (from lecturers to deans)” (Sugimoto & Larivière, 2023, p. 177).

Academic salaries also play a role in academic work expectations and departure decisions, although salaries tend to be more important in academic careers for men, and the workplace climate tends to be more important than work–life balance for women (O’Meara et al., 2016; Spoon et al., 2023). Unfulfilled expectations and broken contracts about professional relationships, the nature of faculty work, and the reward system, possibly including various pay inequities and forms of gender discrimination, shape departure decisions (Kwiek & Szymula, 2025; O’Meara et al., 2016).

An additional wider research context for our study is provided by an array of studies on gender differences in competitive behaviors, negotiations, and wage expectations beyond academia. The studies most closely related to our examination of salary expectations discuss gender differences in wage expectations before labor market entry versus actual wage differences (Kiessling et al., 2024); differences in salary career dynamics of graduates from MBA studies from top business schools by gender (Bertrand et al., 2010); compensation negotiation dilemma and higher social penalties for women for negotiating for higher pay (Bowles & Babcock, 2013); gender wage gaps in expectations (during studies) and realizations (after graduation; Filippin & Ichino, 2005); gender differences in competition and in competitive behaviors (Niederle & Vesterlund, 2008); the “ask gap” in salaries resulting in gender pay inequality (Roussille, 2024a, 2024b); and gender gaps in salary negotiations, or asking for lower salaries and getting lower starting salaries (Säve-Söderbergh, 2019a, 2019b).

This strand of research concerns gender differences in salary expectations, salary demands, and the initiation of negotiations with employers. This tradition is often framed in the form of the “women do not ask” argument, although its most recent versions are much more nuanced. The most important claim is not that women are less willing than men to negotiate. Differences between men and women in asking or claiming remuneration emerge from a combination of expectations, social norms, a sense of entitlement, the anticipation of social sanctions, and institutional ambiguity (Bowles et al., 2007; Small et al., 2007). From this perspective, salary expectations do not mean only the private preferences of the employee. Rather, they are socially structured claims concerning what can be reasonably expected and what costs for the employee may result from asking itself.

The literature shows that differences between men and women in salary negotiations are strongly dependent on the context. Women less often initiate negotiations when the situation is ambiguous and when the very possibility of negotiating is not clearly presented as appropriate or permissible. Small et al. (2007) showed that the very framing of a situation as an opportunity for negotiation affects whether women and men enter into bargaining over remuneration. Leibbrandt and List (2015), in a large natural field experiment, showed that explicit information about the negotiability of remuneration changes the gendered patterns of applying and negotiating among men and women. It may be that men and women read institutional signals concerning salary negotiations differently. This may mean that there are no stable gender differences concerning financial ambitions or financial preferences.

A mechanism linked to this phenomenon is social backlash, that is, a negative social reaction to behaviors considered to violate norms (Amanatullah & Tinsley, 2013). Bowles et al. (2007) showed in their work that women may bear social costs for initiating salary negotiations, especially when they violate expectations concerning politeness and modesty. Amanatullah and Morris (2010) also argued that gender differences in assertive negotiation are mediated by women’s fear of backlash. These differences decrease when women negotiate on behalf of others, and not on their own behalf. An important implication follows from these studies: lower salary claims by women should not be automatically interpreted as weaker preferences or a lower valuation of their own work. Lower salary claims may also reflect rational adaptation to anticipated social sanctions (Bowles & Babcock, 2013a, 2013b).

The most recent research in economics has moved this literature from laboratory conditions to large field studies concerning salary demands. Säve-Söderbergh (2019a, 2019b), using Swedish data on salary negotiations among graduates entering the labor market, showed that women formulated lower salary demands and received lower starting salaries at the same level of demand. Roussille’s (2024a, 2024b) work on the “ask gap” similarly shows that lower salary demands by women may play a central role in producing gender pay inequalities before employers formulate their final offer. These studies are particularly important for the present article because they shift attention from realized salaries to expected or demanded salaries. This means shifting attention to subjective monetary claims before remuneration is actually determined.

This distinction is particularly important in the academic sector. A large part of the literature on academic salaries analyzes salaries actually received and asks whether women and men are remunerated differently after taking into account such factors as productivity, position, discipline, institution, and experience. By contrast, the present study analyzes expected salary: what salary scientists themselves consider appropriate for their current academic position. The analysis is therefore shifted upstream in the process: from salary outcomes to the formulation of salary claims. In a relatively closed Polish academic system, expected salary does not translate directly into actual salary; however, precisely for this reason it becomes an analytically valuable indicator: it makes it possible to capture the level of monetary claim that scientists attach to their own work under conditions in which actual salaries are institutionally constrained.

The Polish higher education system consists of a dominant public sector and a minority private sector, which is excluded from the present study. In the public sector, employing in 2026 approximately 80,000 scientists and academic teachers who are state employees, salary ranges are closely linked to academic position. In other words, very similar salary levels apply regardless of the institution and regardless of the academic field. As a rule, therefore, the salaries of women and men do not differ substantially. In addition to their base salary, academics also receive a seniority allowance, commonly referred to as years-of-service pay—up to a maximum of 20% after 20 years of employment—as well as various salary supplements related to the performance of institutional functions, such as director, dean, and similar positions. Salary supplements may also include, to varying degrees, additional funds from research grants and from teaching part-time students. For the past two decades, academic salaries in Poland have been widely regarded as low, as have research expenditures in higher education. In the first quarter of 2026, the average gross salary of a full professor was PLN 9,650 and was comparable to the average salary in industry in the same period, amounting to PLN 9,000. Average salaries across all academic positions in public universities are set in close relation to the average salary of a full professor. The “up or out” mechanism does not work in the Polish context: the vast majority of scientists work in the system for decades and Poland have one of the lowest attrition rates (and, consequently, one of the highest survival rates) among 38 OECD countries (Kwiek & Szymula, 2025).

The Polish academic context therefore constitutes a useful case that empirically extends the “women do not ask” literature. In systems such as the Polish one, in which there is minimal scope for conducting individual salary negotiations, the expectations of men and women remain invisible in actually negotiated salaries and are more visible in declared salary expectations. If women and men differ in the level of salaries they consider appropriate, we may point to an existing “expectation gap” even where existing salary scales compress actual salaries. By contrast, if women’s expected salaries are close to men’s expected salaries, despite extensive international evidence on gendered differences in negotiation and behaviors related to asking for remuneration, this would indicate that the mechanisms shaping salary expectations in academia are more complex than a simple model of women’s lower aspirations would suggest. The present study therefore links the literature on academic salaries with research on gendered salary expectations and negotiation for higher pay, analyzing whether differences between men and women appear not only in salaries, but also in subjective monetary claims. These claims are formulated by scientists toward the value of their own academic work and expressed directly in the survey (theoretical frameworks related to women in science are detailed in, e.g., Kwiek & Roszka, 2021, 2022).

# Data and methods

## Large-scale academic survey

The survey questionnaire was designed based on the literature on academic profession surveys and developed to collect data from individuals with at least a single scientific publication (research-active scientists) who had a publicly available email address in the Scopus database in January 2023. Our target population included all internationally visible Polish scientists and scholars. The survey was conducted using the Qualtrics platform between May and September 2023, with two reminders.

The survey link was sent to 65,300 individuals, of whom 13,694 viewed the survey. The survey was fully completed by 10,788 individuals. The final complete response rate in the survey was 16.52%, which should be considered a good result for a detailed nationwide survey where the median completion time was 40 min.

## Data linkage: survey and bibliometric datasets

The study used data from two distinct sources, using the idea of an extended survey (Salganik, 2018; Das & Emery, 2023): the Scopus bibliometric database and the survey. The links in integrating the two databases were Scopus Author IDs. The Scopus metadata dataset and the survey dataset were merged deterministically (rather than probabilistically as in our earlier study; see Kwiek & Roszka, 2021).

In addition, the national administrative registry of all Polish scientists (the RADON database) was used to compare our sample with distributions of the population of Polish scientists active in 2023 by selected parameters (gender, age, position, and academic field). The RADON database includes all individuals employed in all sectors of Polish science, and it was used to confirm the representativeness of the survey.

Invitations to complete the survey were sent to scientists for whom we had (1) a wide range of bibliometric-type raw data (e.g., total publishing output, individual 4-year FWCI) and (2) data resulting from bibliometric data processing (All Science Journal Classification or ASJC discipline-modal value; individual-level lifetime productivity, full-counting prestige-normalized productivity; membership in selected classes of scientists; institutional research intensity; general collaboration intensity; international collaboration intensity; year of first publication; average team size; and lifetime median journal prestige, see Kwiek & Roszka, 2024a, 2024b)

We used a simple random sampling method (an “equal probability of selection method”; Hibberts et al., 2012, p. 55); every Polish scientist present in Scopus-indexed publications had an equal chance of being selected for the study, with individualized invitations to participate sent to 65,300 academics, or all academics whose email addresses were available in the Scopus dataset in early 2023. No groups of scientists were systematically excluded from the sampling frame (no members of the sampling frame had no or limited chances for inclusion in the sample; Bryman, 2012, p. 187). However, it is not possible to state to what extent the pool of respondents differs from the pool of non-respondents, and consequently, to state whether “non-response bias” was present (Stoop, 2012, p. 122).

As in every survey, a key issue was to ensure its representativeness. We see the coverage error as relatively small: The vast majority of Polish scientists in STEM, medicine (MED), and the selected four social science disciplines publish articles and papers in conference proceedings in Scopus-indexed journals. The four non-STEM disciplines examined were business, management, and accounting (BUS), economics, econometrics, and finance (ECON), psychology (PSYCH), and social sciences (SOC). The fifth non-STEM discipline, humanities (HUM; 537 or 4.98% of the sample), was underrepresented in the Scopus dataset. However, our research was focused on gender differences in financial expectations, and we assumed for the purposes of this research that men and women in HUM were underrepresented to the same degree.

## Data and sample

Then, for each individual, the dominant academic discipline within the ASJC discipline classification was calculated (one of 334 ASJC disciplines at the four-digit level and one of 27 at the two-digit level). We used all cited references in all research articles published lifetime by every individual. All cited references were linked to journals in which they were published and to their Scopus ASJC disciplines (one or more).

The dominant discipline for a scientist was the discipline with the highest number of occurrences in an individual publication portfolio. For individuals who were characterized by more than one modal discipline, the discipline was drawn. Scientists for whom multidisciplinary (MULTI) was the modal discipline were removed from the sample, as well as scientists from eight ASJC disciplines with numbers too low (cutoff point: 100 observations). Table 1 shows the study sample.

**Table 1** Study sample by gender, age group, position, discipline, and membership in two classes of researchers by internationalization (internationalists vs. the rest or locals) and academic attitude (research-oriented vs. the rest), with significance tests for differences in fractions

| | | Total | | Men | Women |
|---|---|---|---|---|---|
| Age group | Total | $N = 10{,}788$ | % (col) | $N = 5575$ | $N = 5213$ |
| | 29 and less | 363 | 3.4 | 3.6 | 3.2 |
| | 30–39 | 2515 | 23.3 | 22.5 | 24.1 |
| | 40–49 | 3455 | 32.0 | 29.3 | 35.0* |
| | 50–59 | 2615 | 24.2 | 23.3 | 25.3* |
| | 60–69 | 1425 | 13.2 | 15.5 | 10.7 |
| | 70 and more | 415 | 3.9 | 5.8 | 1.8 |
| Academic position | Research Assistant | 1892 | 17.5 | 16.5 | 18.6* |
| | Assistant Professor | 5361 | 49.7 | 45.6 | 54.1* |
| | Associate Profesor | 2338 | 21.7 | 23.2 | 20.0 |
| | Full Professor | 1198 | 11.1 | 14.6 | 7.3 |
| Institutional type | Higher education inst | 8679 | 17.3 | 17.2 | 17.3 |
| | Others | 1656 | 82.7 | 82.8 | 82.7 |
| Discipline | AGRI | 699 | 6.8 | 6.3 | 7.4 |
| | HUM | 537 | 7.5 | 7.9 | 7.1 |
| | BIO | 209 | 5.2 | 4.1 | 6.5 |
| | BUS | 472 | 2.0 | 1.6 | 2.5 |
| | CHEM | 243 | 4.6 | 4.9 | 4.3 |
| | COMP | 294 | 2.4 | 3.5 | 1.2 |
| | EARTH | 264 | 2.9 | 3.2 | 2.5 |
| | ECON | 107 | 2.6 | 2.6 | 2.5 |
| | ENER | 889 | 1.0 | 1.1 | 1.0 |
| | ENG | 426 | 8.7 | 13.1 | 3.9 |
| | ENVI | 771 | 4.1 | 3.1 | 5.3 |
| | MATER | 419 | 4.1 | 4.8 | 3.3 |
| | MATH | 194 | 1.9 | 2.8 | 0.9 |
| | MED | 2475 | 24.1 | 19.1 | 29.5 |
| | NEURO | 116 | 1.1 | 1.0 | 1.3 |
| | PHYS | 443 | 4.3 | 6.7 | 1.8 |
| | PSYCH | 323 | 3.1 | 2.2 | 4.1 |
| | SOC | 1390 | 13.5 | 12.0 | 15.2 |
| Disciplinary cluster | MED | 2591 | 22.9 | 18.1 | 28.2 |
| | Non-STEM | 3474 | 32.2 | 30.2 | 34.3 |
| | STEM | 4723 | 44.9 | 51.7 | 37.5 |
| Collaboration orientation | Internationalists | 6182 | 62.2 | 63.8 | 60.4 |
| | Rest (or Locals) | 3765 | 37.8 | 36.2 | 39.6 |
| Research orientation | Research-oriented | 3386 | 31.4 | 33.4 | 29.2 |
| | Rest | 7402 | 68.6 | 66.6 | 70.8 |

*$p < 0{,}05$

Respondents reported their salary expectations in Polish zloty (PLN) per month; however, to make the article more accessible to an international readership, the values were converted into US dollars using the exchange rate from the last day of 2025 (1 USD = 3.6016 PLN). The study covered scientists and scholars from three large sectors: higher education institutions, institutes of the Polish Academy of Sciences, and research institutes. However, the modelling sample was restricted to respondents employed in higher education institutions only. For the remaining sectors, the relevant variables contained systematic missing values because the corresponding questions were not asked; the questionnaire automatically skipped them.

The ASJC discipline codes were as follows: AGRI Agricultural and Biological Sciences; HUM Arts and Humanities; BIO Biochemistry, Genetics, and Molecular Biology; BUS Business, Management, and Accounting; CHEM Chemistry; COMP Computer Science; EARTH Earth and Planetary Sciences; ECON Economics, Econometrics, and Finance; ENER Energy; ENG Engineering; ENVI Environmental Science; MATER Materials Science; MATH Mathematics; MED Medicine; NEURO Neuroscience; PHYS Physics and Astronomy; PSYCH Psychology; and SOC Social Sciences. The included non-STEM disciplines were BUS, ECON, HUM, PSYCH, and SOC.

# Results

## Expected salary by academic orientation, top performance, and international collaboration

Table 2 presents a relatively clear, although not entirely uniform, picture of gender differences in salary expectations. The pattern is simple: the lower the career stage, the larger and more frequently statistically significant these differences are; conversely, at higher career stages, gender differences in salary expectations become progressively less pronounced.

In the case of research internationalization, gender differences are particularly visible at the early stages of academic careers. We contrast internationals (INT) and locals (LOC): scientists who characterize their research as “international in scope” and as “local in scope”, respectively. Among research assistants in the group of locals, men report a median expected salary of USD 1831, compared with USD 1602 for women ($p < 0.001$), indicating a substantial and statistically significant difference. In the group of internationals, the difference is smaller (USD 1903 vs. USD 1831) and no longer statistically significant ($p = 0.154$). A similar pattern is observed among assistant professors—for example, in the INT group, median expectations amount to USD 2383 for men and USD 2288 for women ($p < 0.001$). At the full professor level, the differences lose statistical significance—for instance, in the INT group, USD 3803 versus USD 3517, with $p = 0.184$.

The pattern becomes even more pronounced when research orientation (research-oriented vs. the rest) is taken into account. Among research-oriented research assistants, the median expected salary amounts to USD 2,060 for men and USD 1831 for women ($p = 0.001$). Among assistant professors, the difference is larger: USD 2,746 versus USD 2288 ($p < 0.001$). Interestingly, even where the medians are identical (e.g., USD 2288 vs. USD 2288 in the “rest” group), the Mann–Whitney test still indicates statistical significance ($p = 0.001$), suggesting that the differences are embedded in the overall distribution rather than only at its center. At the full professor level, the differences again lose statistical significance—for example, USD 3662 versus USD 3441, with $p = 0.388$.

**Table 2** Positional distribution of expected monthly salary (median, Q1, Q3, and share at maximum; in USD) by gender, academic position, and research characteristics (research orientation, top performer status, and international collaboration) (exchange rate as of December 31, 2025: 1 USD = 3.6016 PLN)

| Section | Position | Group | Men | | | | Women | | | | |
|---|---|---|---|---|---|---|---|---|---|---|---|
| | | | Median | Q1 | Q3 | % max | Median | Q1 | Q3 | % max | MWp |
| Internationalisation in research | Research Assistant | INT | 1903 | 1377 | 2746 | 1.8 | 1831 | 1413 | 2288 | 0.5 | 0.154 |
| | | LOC | 1831 | 1493 | 2331 | 1.2 | 1602 | 1373 | 2060 | 0.5 | 0.000 |
| | | Total | 1851 | 1403 | 2746 | 1.5 | 1623 | 1373 | 2189 | 0.5 | 0.000 |
| | Assistant Professor | INT | 2383 | 2060 | 3209 | 1.2 | 2288 | 2030 | 2756 | 0.8 | 0.000 |
| | | LOC | 2288 | 1960 | 2746 | 0.9 | 2279 | 1883 | 2746 | 0.4 | 0.008 |
| | | Total | 2288 | 2060 | 2955 | 1.1 | 2288 | 1960 | 2746 | 0.6 | 0.000 |
| | Associate Professor | INT | 3198 | 2517 | 3706 | 2.6 | 2756 | 2290 | 3443 | 1.7 | 0.000 |
| | | LOC | 2755 | 2288 | 3453 | 2.3 | 2746 | 2288 | 3433 | 0.8 | 0.001 |
| | | Total | 2975 | 2373 | 3662 | 2.5 | 2746 | 2288 | 3433 | 1.4 | 0.000 |
| | Full Professor | INT | 3803 | 3362 | 4711 | 7.1 | 3517 | 2975 | 4577 | 7.3 | 0.184 |
| | | LOC | 3433 | 2746 | 4577 | 3.2 | 3433 | 2756 | 4577 | 6.3 | 0.811 |
| | | Total | 3662 | 2975 | 4592 | 6.3 | 3451 | 2806 | 4577 | 7.1 | 0.190 |
| Research orientation | Research Assistant | Research-oriented | 2060 | 1602 | 2861 | 3 | 1831 | 1423 | 2288 | 0.5 | 0.001 |
| | | Rest | 1641 | 1373 | 2288 | 0.5 | 1602 | 1323 | 2060 | 0.4 | 0.014 |
| | | Total | 1851 | 1393 | 2746 | 1.7 | 1617 | 1373 | 2284 | 0.4 | 0.000 |
| | Assistant Professor | Research-oriented | 2746 | 2060 | 3433 | 1.1 | 2288 | 2007 | 2746 | 0.7 | 0.000 |
| | | Rest | 2288 | 2060 | 2746 | 1.3 | 2288 | 1950 | 2746 | 0.6 | 0.001 |
| | | Total | 2288 | 2060 | 2975 | 1.2 | 2288 | 1960 | 2746 | 0.7 | 0.000 |
| | Associate Professor | Research-oriented | 3353 | 2517 | 4119 | 3.5 | 2771 | 2308 | 3457 | 1.7 | 0.015 |
| | | Rest | 2836 | 2308 | 3462 | 1.9 | 2746 | 2288 | 3433 | 1.1 | 0.000 |
| | | Total | 2975 | 2333 | 3661 | 2.4 | 2746 | 2288 | 3433 | 1.3 | 0.000 |
| | Full Professor | Research-oriented | 3662 | 2875 | 4684 | 7.6 | 3441 | 2766 | 4585 | 10.3 | 0.388 |
| | | Rest | 3492 | 2808 | 4587 | 5.4 | 3452 | 2835 | 4577 | 6 | 0.548 |
| | | Total | 3553 | 2836 | 4587 | 6.2 | 3444 | 2786 | 4577 | 7.3 | 0.296 |

**Table 2** (continued)

| Section | Position | Group | Men | | | | Women | | | | |
| --- | --- | --- | --- | --- | --- | --- | --- | --- | --- | --- | --- |
| | | | Median | Q1 | Q3 | % max | Median | Q1 | Q3 | % max | MWp |
| Top performers | Research Assistant | Rest | 2021 | 1493 | 2746 | 1.8 | 1607 | 1373 | 2288 | 0.5 | 0.000 |
| | | Total | 1851 | 1384 | 2746 | 1.8 | 1612 | 1373 | 2284 | 0.5 | 0.000 |
| | | TP | 1602 | 1373 | 2085 | 1.7 | 1811 | 1379 | 2134 | 0 | 0.390 |
| | Assistant Professor | Rest | 2298 | 2060 | 2975 | 1.2 | 2288 | 1960 | 2746 | 0.6 | 0.000 |
| | | Total | 2291 | 2060 | 2975 | 1.2 | 2288 | 1960 | 2746 | 0.7 | 0.000 |
| | | TP | 2288 | 2060 | 2757 | 2.3 | 2288 | 1950 | 2746 | 1.1 | 0.083 |
| | Associate Professor | Rest | 2975 | 2308 | 3559 | 2.5 | 2746 | 2288 | 3433 | 1.3 | 0.000 |
| | | Total | 2975 | 2348 | 3661 | 2.4 | 2746 | 2288 | 3433 | 1.3 | 0.000 |
| | | TP | 3208 | 2667 | 4119 | 1.7 | 2923 | 2288 | 3492 | 1.9 | 0.203 |
| | Full Professor | Rest | 3458 | 2774 | 4577 | 5.6 | 3443 | 2774 | 4577 | 6.7 | 0.747 |
| | | Total | 3557 | 2863 | 4592 | 6.2 | 3444 | 2792 | 4577 | 7.4 | 0.310 |
| | | TP | 4119 | 3433 | 5492 | 8.8 | 4045 | 2841 | 4586 | 12.2 | 0.180 |

In the case of research top performers (the top 10% of scientists in terms of research productivity calculated using Scopus database) versus the rest (the remaining 90% of scientists), the picture is less straightforward. Among research assistants outside the top performer group, the difference is large (USD 2021 vs. USD 1607; $p < 0.001$), whereas within the top performer group itself the pattern is even reversed (USD 1602 vs. USD 1811), although without statistical significance ($p = 0.390$). At higher academic ranks, the differences are small and generally statistically insignificant—for example, among full professors classified as top performers, USD 4119 versus USD 4045 ($p = 0.180$).

It should also be noted that the proportion of responses at the maximum level (PLN 30,000) increases with academic rank. Among full professors, this already accounts for about ten percent of responses (e.g., 8.8% of men and 12.2% of women among top performers), effectively “flattening” the upper tail of the distribution. Consequently, identical Q3 values (e.g., USD 4577 in many groups) do not imply identical distributions; rather, they indicate that responses are reaching the upper limit of the scale.

Overall, gender differences are most visible and statistically significant at the early stages of academic careers (often amounting to USD 200–500 in median monthly expectations). At the professor level, however, although nominal differences still persist, they cease to be statistically significant.

## Relative approaches: the two indexes

### Relative presence index (RPI) for top expected-salary academics among men and women

Constructing the first index (RPI for men and women), we consider the fact that men and women scientists populate different domains (e.g., discipline, age group, academic position) in different percentages, so that the percentages and numbers of top expected-salary academics by gender need to be referred to percentages and numbers of men and women within these domains.

And constructing the second index (Relative Expectations Index, REI for men and women), we assume that a useful approach to comparing the financial expectations of men and women in bivariate analyses is to analyze their median expected salary values within selected domains.

We were interested in the relative presence of female top expected-salary academics among all top expected-salary academics, normalizing the proportion of women among the top expected-salary academics in a given domain (e.g., age group, academic position, discipline) to the proportion of women in the population of scientists in that domain. A higher proportion of women in a domain should be reflected by a higher proportion of women among the top expected-salary academics in that domain (we previously used the RPI in a study on research top performers; Kwiek & Roszka, 2024b, 2025b.

Interpretation of the RPI is straightforward. An RPI for women in the class of top expected-salary academics equaling 1 means exactly the same relative presence of men and women among top expected-salary academics. If, for instance, in the class of top expected-salary academics at a given academic position 30% are women, and the share of women in this domain is 30%, then the RPI for women is 1. Although the numbers may confirm the simple fact that men top expected-salary academics in a given domain outnumber women top expected-salary academics, the RPI for men (or for women) provides a more adequate and intuitively understandable measure of their presence among top expected-salary academics.

The RPI shows whether men or women are overrepresented ($RPI > 1$) or underrepresented ($RPI < 1$) in a given domain compared to their proportion in the general population (Table 3, Panel A). The relationship between the RPI for men and that for women is harmonic (if for men aged 30–39 years the RPI is 2.03, then for women aged 30–39 years the RPI is 0.49: 1/2.03).

Most importantly, overall, men were 56% overrepresented ($RPI = 1.56$) in the group of top expected-salary academics relative to their proportion in the entire pool. Conversely, the representation of women in the group of top expected-salary academics was only 64% of the representation of men in this group.

The overrepresentation of men was evident not only in the general population but also in all the domains analyzed (age brackets, positions, institutional types, disciplines, and the two surveyed research orientations). There was no domain in which women were overrepresented among top expected-salary academics.

In terms of age, there was a clear trend of decreasing overrepresentation of men as age increased. Among the youngest age group, the RPI for men was as high as 3.64 (that is, men were overrepresented there 2.64 times more than their proportion in the population indicates). As the respondents aged, the value decreased, and in the oldest groups the overrepresentation was lower than in the entire population.

Academic position also revealed a similar decreasing trend. The highest RPI for men was observed among research assistants ($RPI = 2.11$), and with subsequent positions, the value dropped to 1.23 for full professors. In terms of discipline, by far the highest overrepresentation of men among top expected-salary academics was observed in COMP ($RPI = 5.05$). In terms of research orientation and collaboration patterns, the RPIs for men were not significantly different from the RPIs for the entire population.

## Relative expectations index (REI) for men and women

The REI for men can be used to examine the extent to which men, across selected domains, report higher expected salaries than women.The following algorithm was used: The REI for men in a given domain is the quotient of the median expectation of all men and the median expectation of all women in that domain.

The REI measures the differences in financial expectations between men and women in the group of top expected-salary academics (Table 3, Panel B) and in the entire population of scientists (Table 3, Panel C). An REI value for men that is higher than 1 in a domain means that men had higher financial expectations than women in that domain, while an REI value lower than 1 means that women had higher financial expectations in that domain.

The REI values were substantially lower than the RPI values, suggesting that while men were definitely more likely to be among the top expected-salary academics, their salary expectations were on average similar to those of women. This is one of the most intriguing results of the study, since based on vast literature on gender pay gap in academia and beyond, we expected that men’s average financial expectations would be clearly higher compared to those of women. However, our initial assumptions did not find empirical confirmation.

In the group of top expected-salary academics expected-salary academics (Table 3, Panel B), men expected higher salaries than women, but the REI for men was only 1.05 (that is, the median value for men was only 5% higher than that for women). While the

**Table 3** Two indexes constructed for men and women. The Relative Presence Index (RPI) for top expected-salary academics (Panel A) and the Relative Expectations Index for top expected-salary academics (Panel B) and for all scientists (Panel C), by age group, academic position, discipline, disciplinary cluster, institutional type, collaboration orientation in research, and research orientation. Indexes > 0 denote overrepresentation, indexes < 0 denote underrepresentation

| Feature | Category | Panel A: Relative Presence Index (RPI) for top expected-salary academics | | Panel B: Relative Expectations Index (REI) for top expected-salary academics | | Panel C:Relative Expectations Index (REI) for all | |
| --- | --- | --- | --- | --- | --- | --- | --- |
| | | Men | Women | Men | Women | Men | Women |
| | Total | 1.56 | 0.64 | 1.05 | 0.95 | 1.13 | 0.88 |
| Age group | 29 and less | 3.64 | 0.27 | 1.01 | 0.99 | 1.14 | 0.87 |
| | 30–39 | 2.03 | 0.49 | 1.11 | 0.90 | 1.06 | 0.94 |
| | 40–49 | 1.72 | 0.58 | 1.05 | 0.96 | 1.09 | 0.92 |
| | 50–59 | 1.45 | 0.69 | 1.16 | 0.86 | 1.09 | 0.92 |
| | 60–69 | 1.11 | 0.90 | 1.00 | 1.00 | 1.15 | 0.87 |
| | 70 and more | 1.19 | 0.84 | 0.86 | 1.16 | 1.24 | 0.81 |
| Academic position | Research Assistant | 2.11 | 0.47 | 0.92 | 1.09 | 1.15 | 0.87 |
| | Assistant Professor | 1.42 | 0.70 | 1.11 | 0.90 | 1.00 | 1.00 |
| | Associate Profesor | 1.60 | 0.62 | 0.99 | 1.01 | 1.08 | 0.92 |
| | Full Professor | 1.23 | 0.81 | 0.95 | 1.06 | 1.03 | 0.97 |
| Discipline | AGRI | 1.79 | 0.56 | 0.92 | 1.08 | 1.20 | 0.83 |
| | BIO | 2.96 | 0.34 | 1.20 | 0.84 | 1.09 | 0.92 |
| | BUS | 3.13 | 0.32 | 0.99 | 1.01 | 1.05 | 0.96 |
| | CHEM | 1.47 | 0.68 | 1.05 | 0.95 | 1.18 | 0.85 |
| | COMP | 5.05 | 0.20 | 1.05 | 0.95 | 1.39 | 0.72 |
| | EARTH | 1.52 | 0.66 | 1.25 | 0.80 | 1.19 | 0.84 |
| | ECON | 1.08 | 0.92 | 1.02 | 0.98 | 1.00 | 1.00 |
| | ENER | 1.46 | 0.69 | 1.05 | 0.95 | 1.02 | 0.98 |
| | ENG | 1.89 | 0.53 | 1.06 | 0.94 | 1.03 | 0.97 |
| | ENVI | 1.48 | 0.68 | 1.01 | 0.99 | 1.20 | 0.83 |
| | HUM | 1.39 | 0.72 | 1.20 | 0.83 | 1.20 | 0.84 |
| | MATER | 2.16 | 0.46 | 1.00 | 1.00 | 1.20 | 0.83 |
| | MATH | 1.63 | 0.62 | 1.04 | 0.96 | 1.20 | 0.84 |
| | MED | 1.47 | 0.68 | 1.19 | 0.84 | 1.08 | 0.92 |
| | NEURO | 1.86 | 0.54 | 1.00 | 1.00 | 1.25 | 0.80 |
| | PHYS | 1.45 | 0.69 | 1.11 | 0.90 | 1.04 | 0.96 |
| | PSYCH | 2.06 | 0.48 | 1.12 | 0.90 | 1.08 | 0.93 |
| | SOC | 1.17 | 0.86 | 1.02 | 0.98 | 1.13 | 0.89 |
| Disciplinary cluster | STEM | 2.20 | 0.45 | 1.05 | 0.95 | 1.19 | 0.84 |
| | Non-STEM | 1.38 | 0.72 | 1.05 | 0.96 | 1.15 | 0.87 |
| | MED | 1.48 | 0.68 | 1.22 | 0.82 | 1.11 | 0.90 |
| Institutional type | Higher education | 1.60 | 0.62 | 1.05 | 0.95 | 1.13 | 0.88 |
| | Others | 1.42 | 0.70 | 1.06 | 0.94 | 1.13 | 0.89 |
| Collaboration orientation | Internationalists | 1.64 | 0.61 | 1.08 | 0.93 | 1.02 | 0.98 |
| | Rest (Locals) | 1.32 | 0.76 | 1.04 | 0.96 | 1.19 | 0.84 |

**Table 3** (continued)

| Feature | Category | Panel A: Relative Presence Index (RPI) for top expected-salary academics | | Panel B: Relative Expectations Index (REI) for top expected-salary academics | | Panel C:Relative Expectations Index (REI) for all | |
| --- | --- | --- | --- | --- | --- | --- | --- |
| | | Men | Women | Men | Women | Men | Women |
| Research orientation | Research-oriented | 1.70 | 0.59 | 1.04 | 0.96 | 1.09 | 0.91 |
| | Rest | 1.42 | 0.70 | 1.09 | 0.92 | 1.14 | 0.88 |

RPI for men in terms of selected domains was always $> 1$, the differences between men and women in terms of REI were very weak, and there were domains in which women actually formed higher median financial expectations than men.

Among top expected-salary academics, women in the oldest age group had slightly higher financial expectations (by 16%) than men (REI = 1.16). In other domains, women expected slightly higher salaries than men among associate and full professors (REI = 1.01 and REI = 1.06), among research assistants (REI = 1.09), and in the two disciplines of AGRI and BUS (REI = 1.08 and REI = 1.11). Thus, even in these domains, women’s average financial expectations were not significantly higher than men’s. By contrast, in the BIO, EARTH, HUM, and MED disciplines, greater differences can be observed: The expectations of male top expected-salary academics were on average about 20% higher than those of female top expected-salary academics.

On the other hand, the REI for all scientists (Table 3, Panel C) shows that in this group, men always expected salaries at least as high as women – on average, higher by 10%–20% than the overall median, and this ratio was fairly stable across most of the domains. The only value that relatively clearly stood out was the REI in COMP – where men reported expectations about 40% higher than women.

## Multidimensional quantile regression approach

In this section, we apply quantile regression as the main statistical technique, which is justified by the nature of the analyzed variable (the “top expected salary”) and the need to capture heterogeneous effects across its distribution. Because expected salary is strongly right-skewed, bounded at the upper end of the questionnaire scale, and characterized by substantial heterogeneity across respondents, quantile regression is particularly suitable as it allows effects to vary across different parts of the conditional distribution. Classical linear regression estimates only the conditional mean of the dependent variable and therefore fails to reveal whether predictors exert different influences at different levels of salary expectations. Introduced by Koenker and Bassett in 1978 and further developed in Koenker’s seminal monograph (Koenker, 2005; Koenker & Bassett, 1978), quantile regression enables the estimation of conditional quantiles of the dependent variable. This allows us to examine how explanatory variables affect not only the median salary expectations but also the lower and upper parts of the distribution. As a result, the method provides a more nuanced understanding of the underlying relationships than ordinary least squares estimation (OLS), especially when predictor effects are not constant across quantiles.

In parallel, in order to verify the robustness of the obtained results, additional models were estimated using classical OLS regression, treated as a robustness check analysis. This approach makes it possible to assess the extent to which conclusions regarding the direction and statistical significance of the effects remain consistent between the conditional mean approach and the quantile-based approach. Comparing the two methods also enables the identification of cases in which averaging effects in the OLS model masks substantial heterogeneity in relationships across different parts of the dependent variable distribution. For the purposes of the model estimation, a subsample of 7,911 scientists reporting a higher education institution as their primary place of employment was extracted, representing almost three quarters (73.33%) of the total sample.

The results demonstrate that the relationships between the analyzed factors and expected salary differ across levels of salary aspirations. The models estimated for different quantiles are relatively similar in terms of fit (pseudo-$R^2$ approximately 0.19–0.21), while the OLS results ($R^2 = 0.328$) are closest to those observed around the median.

Age does not play a significant role at the lowest levels of salary expectations ($\tau = 0.10$: 1.2; CI $-0.7$, 3.1; non-significant), but its importance increases with the level of expected salary: for the median, the effect already amounts to 6.3 (CI 3.3, 9.4; $p < 0.001$), and for the highest quantile it reaches 18.4 (CI 10.7, 26.0; $p < 0.001$). In the OLS model, the effect is positive but moderate (5.8; CI 2.4, 9.2).

Academic position shows a strong positive association with expected salary. For assistant professors, the effect ranges from approximately USD 613 to USD 695 (e.g., $\tau = 0.50$: 694.9; CI 608.0, 781.7), whereas for associate professors it increases from 1060.1 (CI 1018.3, 1101.8) to 1508.2 (CI 1245.8, 1770.6). The strongest effect is observed for full professors—from 1659.1 (CI 1594.2, 1724.1) at $\tau = 0.10$ to as much as 2638.8 (CI 2277.3, 3000.3) at $\tau = 0.90$ (all $p < 0.001$). The OLS estimate (2188.6; CI 2024.7, 2352.6) remains close to the middle-range values (Table 4).

The number of children has a positive and statistically significant effect (e.g., $\tau = 0.10$: 45.3; CI 32.5, 58.2; $\tau = 0.75$: 74.8; CI 36.5, 113.1; OLS 74.6; CI 48.7, 100.6), as does co-authorship intensity (e.g., $\tau = 0.50$: 2.6; CI 1.8, 3.3; $\tau = 0.90$: 3.6; CI 1.6, 5.5). The association between father's education and expected salary becomes stronger—from 35.8 (CI 9.9, 61.7; $p = 0.007$) to 277.7 (CI 160.1, 395.2; $p < 0.001$). In the OLS model, the effect amounts to 141.0 (CI 89.2, 192.8).

In the case of financial motivation for conducting scientific research, a clearly negative effect is observed—for example, for the median the estimate equals $-120.6$ (CI $-167.7$, $-73.5$; $p < 0.001$), although in the highest quantile the effect loses statistical significance (the CI includes zero). Similarly strong and negative is the effect of the variable “Pay important” (e.g., $\tau = 0.90$: $-185.3$; CI $-312.5$, $-58.1$). Negative effects are also associated with the perception of a poor national climate for academic careers (e.g., $\tau = 0.90$: $-230.0$; CI $-349.2$, $-110.8$; $p < 0.001$).

By contrast, factors related to research activities and the institutional environment are positively associated with expected salary across the distribution. For IDUB institutions (10 Polish universities selected for the first Polish national research excellence initiative for 2020–2026), the effect increases from 67.8 (CI 39.4, 96.3) to 235.5 (CI 158.6, 312.5), while for internationalization in research it rises from 42.0 (CI 14.3, 69.7) to 256.3 (CI 133.7, 378.8)—all statistically significant. A similar pattern is observed for research orientation (e.g., $\tau = 0.90$: 511.3; CI 328.2, 694.4).

Intrinsic motivations to conduct research have a positive and statistically significant effect (e.g., $\tau = 0.50$: 67.5; CI 13.8, 121.2), whereas the variable “interesting job” is significant only in the higher quantiles (e.g., $\tau = 0.75$: 101.1; CI 16.0, 186.2). Cognitive

**Table 4** Results of quantile regression and OLS models for appropriate salary expectations (in USD): parameter estimates, 95% confidence intervals, *p*-values, and model fit statistics (for variable definitions, see Table 5)

| Variable | tau | | | | tau | | | | tau | | | |
| --- | --- | --- | --- | --- | --- | --- | --- | --- | --- | --- | --- | --- |
| | 0.10 | | | | 0.25 | | | | 0.50 | | | |
| | pseudo—R^2 = 0.192 | | | | pseudo—R^2 = 0.185 | | | | pseudo—R^2 = 0.206 | | | |
| | est | LB | UB | *p*-value | est | LB | UB | *p*-value | est | LB | UB | *p*-value |
| (Intercept) | 884.1 | 793.7 | 974.4 | 0.000 | 742.3 | 627.8 | 856.8 | 0.000 | 823.4 | 660.1 | 986.6 | 0.000 |
| Age | 1.2 | −0.7 | 3.1 | 0.232 | 3.4 | 1.3 | 5.6 | 0.002 | 6.3 | 3.3 | 9.4 | 0.000 |
| Assistant Professor | 612.8 | 575.3 | 650.2 | 0.000 | 684.1 | 642.0 | 726.1 | 0.000 | 694.9 | 608.0 | 781.7 | 0.000 |
| Associate Professor | 1060.1 | 1018.3 | 1101.8 | 0.000 | 1213.3 | 1149.2 | 1277.4 | 0.000 | 1379.6 | 1267.7 | 1491.6 | 0.000 |
| Full Professor | 1659.1 | 1594.2 | 1724.1 | 0.000 | 1970.7 | 1847.2 | 2094.3 | 0.000 | 2197.5 | 2030.5 | 2364.5 | 0.000 |
| Children | 45.3 | 32.5 | 58.2 | 0.000 | 58.0 | 41.0 | 75.1 | 0.000 | 50.6 | 27.0 | 74.3 | 0.000 |
| Co-authorship | 1.8 | 1.3 | 2.2 | 0.000 | 2.4 | 1.9 | 3.0 | 0.000 | 2.6 | 1.8 | 3.3 | 0.000 |
| Father’s education | 35.8 | 9.9 | 61.7 | 0.007 | 66.2 | 31.5 | 100.8 | 0.000 | 131.8 | 82.4 | 181.3 | 0.000 |
| Financial motive | −70.7 | −96.2 | −45.2 | 0.000 | −72.4 | −108.0 | −36.9 | 0.000 | −120.6 | −167.7 | −73.5 | 0.000 |
| IDUB | 67.8 | 39.4 | 96.3 | 0.000 | 118.9 | 80.1 | 157.7 | 0.000 | 193.3 | 141.0 | 245.6 | 0.000 |
| Interesting job | −12.0 | −45.7 | 21.8 | 0.488 | 43.3 | 3.5 | 83.0 | 0.033 | 29.9 | −22.9 | 82.7 | 0.267 |
| Internal motive | 32.5 | 4.9 | 60.2 | 0.021 | 54.4 | 15.1 | 93.6 | 0.007 | 67.5 | 13.8 | 121.2 | 0.014 |
| International | 42.0 | 14.3 | 69.7 | 0.003 | 70.1 | 33.9 | 106.4 | 0.000 | 132.5 | 83.9 | 181.1 | 0.000 |
| Knowledge motive | 1.1 | −26.7 | 28.8 | 0.940 | 29.4 | −10.8 | 69.5 | 0.151 | 58.1 | 6.5 | 109.8 | 0.027 |
| Male | 50.8 | 20.9 | 80.6 | 0.001 | 115.4 | 71.6 | 159.1 | 0.000 | 187.2 | 127.1 | 247.3 | 0.000 |
| Male × no. of publications | −0.3 | −0.8 | 0.1 | 0.165 | 0.2 | −1.6 | 2.1 | 0.798 | 1.3 | −1.4 | 4.0 | 0.336 |
| Medical field | 41.9 | −4.9 | 88.6 | 0.079 | 66.7 | 27.8 | 105.7 | 0.001 | 216.7 | 138.3 | 295.2 | 0.000 |
| No. of publications | 0.7 | 0.2 | 1.1 | 0.002 | 1.3 | −0.6 | 3.1 | 0.175 | 1.3 | −1.5 | 4.0 | 0.366 |
| Pay important | −106.7 | −148.6 | −64.8 | 0.000 | −113.9 | −156.9 | −71.0 | 0.000 | −147.0 | −196.8 | −97.1 | 0.000 |
| Poor career climate | −83.3 | −110.0 | −56.5 | 0.000 | −78.0 | −114.0 | −42.0 | 0.000 | −133.5 | −181.1 | −85.9 | 0.000 |
| Research only | 11.9 | −24.8 | 48.6 | 0.524 | 59.1 | 14.2 | 104.0 | 0.010 | 46.6 | −13.4 | 106.6 | 0.128 |

**Table 4** (continued)

| Variable | tau | | | | tau | | | | tau | | | |
|---|---|---|---|---|---|---|---|---|---|---|---|---|
| | 0.10 | | | | 0.25 | | | | 0.50 | | | |
| | pseudo—R^2=0.192 | | | | pseudo—R^2=0.185 | | | | pseudo—R^2=0.206 | | | |
| | est | LB | UB | *p*-value | est | LB | UB | *p*-value | est | LB | UB | *p*-value |
| Research-oriented | 49.3 | 13.1 | 85.5 | 0.008 | 85.9 | 37.0 | 134.8 | 0.001 | 187.4 | 120.8 | 254.1 | 0.000 |
| Salary too low | 392.1 | 355.9 | 428.4 | 0.000 | 446.3 | 410.0 | 482.7 | 0.000 | 497.5 | 450.3 | 544.7 | 0.000 |
| Variable | tau | | | | tau | | | | OLS | | | |
| | 0.75 | | | | 0.90 | | | | | | | |
| | pseudo—R^2=0.205 | | | | pseudo—R^2=0.207 | | | | R^2=0.328 | | | |
| | est | LB | UB | *p*-value | est | LB | UB | *p*-value | est | LB | UB | *p*-value |
| (Intercept) | 804.0 | 533.9 | 1074.0 | 0.000 | 1010.0 | 593.1 | 1426.9 | 0.000 | 889.5 | 688.0 | 1091.0 | 0.000 |
| Age | 11.8 | 7.1 | 16.4 | 0.000 | 18.4 | 10.7 | 26.0 | 0.000 | 5.8 | 2.4 | 9.2 | 0.001 |
| Assistant Professor | 636.2 | 478.6 | 793.8 | 0.000 | 602.9 | 372.9 | 832.8 | 0.000 | 655.5 | 549.1 | 761.8 | 0.000 |
| Associate Professor | 1438.9 | 1256.9 | 1620.9 | 0.000 | 1508.2 | 1245.8 | 1770.6 | 0.000 | 1369.4 | 1243.4 | 1495.3 | 0.000 |
| Full Professor | 2357.2 | 2130.9 | 2583.6 | 0.000 | 2638.8 | 2277.3 | 3000.3 | 0.000 | 2188.6 | 2024.7 | 2352.6 | 0.000 |
| Children | 74.8 | 36.5 | 113.1 | 0.000 | 72.8 | 12.1 | 133.5 | 0.019 | 74.6 | 48.7 | 100.6 | 0.000 |
| Co-authorship | 3.3 | 2.3 | 4.4 | 0.000 | 3.6 | 1.6 | 5.5 | 0.000 | 2.5 | 1.7 | 3.4 | 0.000 |
| Father’s education | 158.2 | 84.9 | 231.5 | 0.000 | 277.7 | 160.1 | 395.2 | 0.000 | 141.0 | 89.2 | 192.8 | 0.000 |
| Financial motive | −95.3 | −176.1 | −14.5 | 0.021 | −50.1 | −178.8 | 78.5 | 0.445 | −109.7 | −165.4 | −54.0 | 0.000 |
| IDUB | 235.5 | 158.6 | 312.5 | 0.000 | 180.4 | 65.0 | 295.8 | 0.002 | 173.8 | 118.3 | 229.2 | 0.000 |
| Interesting job | 101.1 | 16.0 | 186.2 | 0.020 | 153.8 | 13.3 | 294.4 | 0.032 | 75.8 | 14.2 | 137.3 | 0.016 |
| Internal motive | 112.5 | 30.9 | 194.1 | 0.007 | 143.4 | 12.0 | 274.8 | 0.032 | 120.3 | 62.0 | 178.7 | 0.000 |
| International | 185.4 | 109.5 | 261.3 | 0.000 | 256.3 | 133.7 | 378.8 | 0.000 | 139.2 | 83.0 | 195.3 | 0.000 |
| Knowledge motive | 68.4 | −13.3 | 150.1 | 0.101 | 96.9 | −28.3 | 222.2 | 0.129 | 55.2 | −2.2 | 112.6 | 0.060 |

**Table 4** (continued)

| Variable | tau | | | | tau | | | | OLS | | | |
|---|---|---|---|---|---|---|---|---|---|---|---|---|
| | 0.75 | | | | 0.90 | | | | | | | |
| | pseudo—R^2 = 0.205 | | | | pseudo—R^2 = 0.207 | | | | R^2 = 0.328 | | | |
| | est | LB | UB | *p*-value | est | LB | UB | *p*-value | est | LB | UB | *p*-value |
| Male | 353.8 | 264.4 | 443.1 | 0.000 | 449.3 | 305.5 | 593.0 | 0.000 | 265.3 | 199.0 | 331.6 | 0.000 |
| Male × no. of publications | −2.1 | −4.8 | 0.6 | 0.131 | 1.8 | −3.0 | 6.6 | 0.457 | −0.9 | −3.2 | 1.4 | 0.449 |
| Medical field | 333.0 | 229.4 | 436.7 | 0.000 | 632.5 | 413.0 | 852.1 | 0.000 | 285.8 | 212.1 | 359.5 | 0.000 |
| No. of publications | 4.6 | 4.1 | 5.1 | 0.000 | 0.9 | −3.5 | 5.3 | 0.697 | 2.7 | 0.6 | 4.8 | 0.011 |
| Pay important | −190.7 | −276.0 | −105.4 | 0.000 | −185.3 | −312.5 | −58.1 | 0.004 | −150.9 | −211.8 | −89.9 | 0.000 |
| Poor career climate | −163.3 | −238.8 | −87.9 | 0.000 | −230.0 | −349.2 | −110.8 | 0.000 | −128.7 | −182.8 | −74.6 | 0.000 |
| Research only | 7.1 | −98.0 | 112.2 | 0.895 | 51.7 | −95.5 | 199.0 | 0.491 | 64.2 | −8.4 | 136.9 | 0.083 |
| Research-oriented | 396.3 | 279.6 | 513.0 | 0.000 | 511.3 | 328.2 | 694.4 | 0.000 | 211.3 | 137.3 | 285.4 | 0.000 |
| Salary too low | 640.0 | 552.9 | 727.2 | 0.000 | 816.6 | 666.7 | 966.5 | 0.000 | 594.3 | 526.2 | 662.3 | 0.000 |

motivation remains non-significant in most cases (with confidence intervals frequently including zero).

The gender effect is positive and clearly increasing: from 50.8 (CI: 20.9, 80.6) at $\tau = 0.10$ to 449.3 (CI 305.5, 593.0) at $\tau = 0.90$ (all $p < 0.001$). The OLS estimate equals 265.3 (CI 199.0, 331.6). The interaction between gender and the number of publications remains statistically insignificant. The number of publications matters primarily in the lower part of the distribution (e.g., $\tau = 0.10$: 0.7; CI 0.2, 1.1), but loses significance in the highest quantile (the CI includes zero). In the OLS model, the effect is positive and significant (2.7; CI 0.6, 4.8). In the case of the medical field, the effect is non-significant at the lowest levels of salary expectations but becomes very strong at the upper end of the distribution ($\tau = 0.90$: 632.5; CI 413.0, 852.1; $p < 0.001$). The strongest effect is observed for the variable “Salary too low”—from 392.1 (CI 355.9, 428.4) to 816.6 (CI 666.7, 966.5), consistently significant and increasing across quantiles. In the OLS model, the estimate amounts to 594.3 (CI 526.2, 662.3).

The findings are broadly consistent across models, but only quantile regression reveals the full picture: many effects—particularly gender, age, academic position, and internationalization—clearly intensify in the upper part of the distribution, which the OLS model is unable to capture.

In the analysis, the OLS model serves a complementary role to quantile regression. Its higher coefficient of determination does not imply that it is a superior model; rather, it reflects a different estimation objective—OLS minimizes the sum of squared residuals and is designed to best fit the conditional mean of the dependent variable. Quantile regression, by contrast, relies on a different loss function and allows the analysis of different parts of the distribution; consequently, its pseudo-$R^2$ values (approximately 0.19–0.21) are not directly comparable with the classical $R^2$ statistic. In the context of the analyzed variable—which is strongly asymmetric and upper-bounded—the crucial issue is capturing the heterogeneity of effects along the distribution, something the OLS model cannot provide by definition.

A comparison of the results shows that OLS produces estimates close to those observed around the median (e.g., for the variable Male: 265.3 in OLS versus 187.2 at $\tau = 0.50$ and 449.3 at $\tau = 0.90$), confirming its averaging character. At the same time, quantile regression reveals pronounced differences in the magnitude of effects—particularly for age, academic position, gender, and internationalization—which systematically increase in the upper quantiles and remain invisible in OLS estimates. This indicates that the linear model masks substantial heterogeneity in the relationships under study, whereas quantile regression is capable of capturing it. In this sense, OLS constitutes a useful robustness check, confirming the general direction of the results, but it does not replace distributional analysis, which is essential for the proper interpretation of the mechanisms shaping salary expectations.

The most evident finding in quantile regression is that the majority of effects increase together with the level of expected salary—the higher the aspirations, the stronger the influence of many variables (see Fig. 1). This applies particularly to academic position, gender, age, internationalization in research, and research orientation (as opposed to teaching oreintation). In the lower quantiles, differences between groups are relatively small, whereas in the upper quantiles, they become highly pronounced. This indicates that the mechanisms shaping high salary expectations are different from—and substantially stronger than—those operating in the lower part of the distribution.

Among the analyzed predictors, academic position is the strongest and most stable factor: the effect increases almost monotonically from assistant professor to full professor and intensifies further in the upper quantiles. A similar pattern is observed for the survey variable “salary too low”, which exerts a very strong positive effect across the entire distribution and becomes even stronger at the highest levels of salary expectations. This suggests that subjective perceptions of being underpaid are strongly associated with higher salary aspirations.

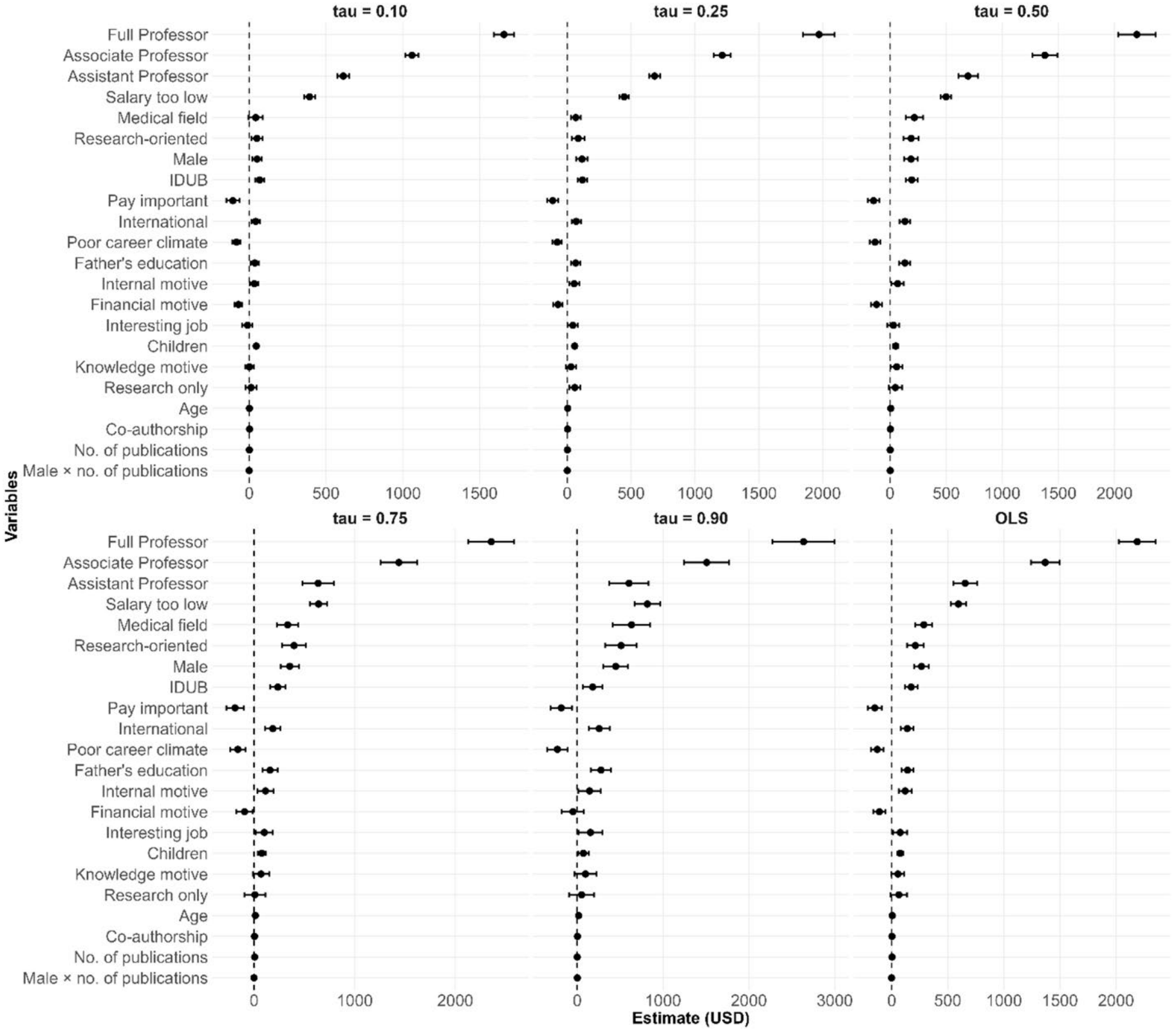

**Fig. 1** Estimated coefficients for expected salary (USD) across quantiles ($\tau = 0.10$–$0.90$) and OLS, with 95% confidence intervals

A clearly increasing gender gap is also visible. The effect of the variable Male is relatively small at lower levels of expected salary but becomes very strong in the upper quantiles. This implies that gender differences emerge primarily among individuals with the highest salary aspirations. At the same time, the lack of a significant interaction with the number of publications suggests that this is not simply an effect of gender differences in publication-based productivity.

Factors related to scientific activity and institutional environment—such as internationalization, affiliation with IDUB universities, and research orientation—have positive effects that also strengthen in the upper part of the distribution. By contrast, variables related to perceptions of the academic system (e.g., poor career climate or strong emphasis on salary as a motivation) exert negative and relatively consistent effects across the entire distribution.

It is also worth noting that some variables have only limited importance or operate only in selected parts of the distribution. For example, the number of publications is significant mainly in the lower and middle quantiles, while it loses significance in the highest quantiles. Similarly, some motivational variables (e.g., “interesting job” and “knowledge motive”) are either weak or unstable in their effects.

Against this background, the OLS model aligns most closely with the results observed around the median—its estimates are generally located “in the middle” of the effects identified through quantile regression. This means that OLS provides a good description of the average case but masks the heterogeneity visible at the tails of the distribution. The key conclusion, therefore, is that an analysis based exclusively on the conditional mean would produce an overly simplified picture. Only quantile regression reveals how heterogeneous the mechanisms shaping salary expectations actually are, particularly among individuals with the highest aspirations. Variables in the regression models are shown in Table 5.

## Discussion and conclusions

We used Polish national survey data integrated with bibliometric data from Scopus ($N = 10{,}788$ scientists and scholars) to explore gender differences in financial expectations in academia, across 18 disciplines. The research design followed a broader idea of ‘enriched asking’ (Salganik 2018), whereby survey data at the micro-level of each observation are integrated with data from other sources. Thus, for each individual respondent who completed the survey, additionally, we had a full publication and citation portfolio from the beginning of their academic career to 2023.

Our results show that research-oriented men on average expect higher median salaries than research-oriented women in their disciplines; male top performers on average have higher salary expectations than female top performers in their disciplines. And male internationalists in research on average have higher salary expectations than female internationalists.

In general, men are 56% overrepresented among top expected-salary academics relative to their share in the general population of scientists. The overrepresentation of men is evident in all the domains analyzed (age bracket, position, institutional type, and discipline).

Interestingly, as age increases, the overrepresentation of men among top expected-salary academics decreases. In the youngest age group, men are represented 2.64 times more than their percentage in the population indicates, but in the oldest age groups, the overrepresentation of men among top expected-salary academics is dramatically lower. Academic position also reveals a similar downward trend: The lowest overrepresentation of men among top expected-salary academics is observed for full professors.

The values of the Relative Expectations Index REI are significantly smaller than those of the Relative Presence Index RPI, suggesting that although men are far more likely to be in the group of top expected-salary academics than women, their financial expectations are, on average, similar compared to women. We expected, based on the vast literature on the gender pay gap in academia (e.g., Balkin & Gomez-Mejia, 2002; Kim et al., 2023), that men’s average financial expectations would be radically higher compared to those of women. However, our data clearly show that this is not the case.

In fact, surprisingly, among top expected-salary academics, men expect only slightly higher pay than women (the median for men is only 5% higher than the median for women). The differences between men and women are very weak, and there are some domains in which women formulate higher financial expectations than men (e.g., women in the oldest age group, by 16%). In the BIO, EARTH, HUM and MED disciplines, larger differences

**Table 5** Variables, regression model

| Pretty term | Variable in the survey | Source | Definition | Coding method |
| --- | --- | --- | --- | --- |
| Salary, USD | q12_1 | Survey | What salary do you consider appropriate for your position? | PLN → USD (q12_1/3.6016) |
| Collaboration share | coop.perc | Scopus | Share of co-authored articles | Percentage |
| Assistant Professor | q4 | Survey | Please indicate your academic position | Assistant Professor = 1 |
| Associate Professor | q4 | Survey | Please indicate your academic position | Associate Professor = 1 |
| Full Professor | q4 | Survey | Please indicate your academic position | Full Professor = 1 |
| International | q23_5 | Survey | International character of research | q23_5 = 5; from 1 = “definitely not” to 5 = “definitely yes” |
| Children | q42 | Survey | Number of children | 1, 2, 3 or more |
| Male | q38 | Survey | Respondent’s gender | q38 = "Male" |
| Medical field | q5 | Survey | Scientific field | q5 = "MED" |
| Poor career climate | q13_4 | Survey | Agreement with the statement: “There are currently no favorable conditions for starting an academic career in my discipline” | q13_4 = 4 or q13_4 = 5; from 1 = “strongly disagree” to 5 = “strongly agree” |
| Research-only orientation | q31 | Survey | Employment in a research position only | q31 = "Research only" |
| Interesting job | q32_7 | Survey | Assessment of your professional situation – an interesting job | q32_7 = 4 or q32_7 = 5; from 1 = “very poor” to 5 = “excellent” |
| Importance of pay | q33_1 | Survey | Importance in professional life – remuneration | q33_1 = 4 or q33_1 = 5; from 1 = “not important at all” to 5 = “very important” |
| Knowledge motivation | q37_1 | Survey | What motivates you to do research? – Creating new knowledge gives me great satisfaction | q37_1 = 5; from 1 = “not at all” to 5 = “to a very large extent” |
| Intrinsic motivation | q37_4 | Survey | What motivates you to do research? – Internal motivation | q37_4 = 5; from 1 = “not at all” to 5 = “to a very large extent” |
| Financial motivation | q37_7 | Survey | What motivates you to do research? – Financial/economic stability | q37_7 = 5; from 1 = “not at all” to 5 = “to a very large extent” |
| Research-oriented | q9_2 | Survey | Research orientation | Research time > 50% of all working time |
| IDUB | IDUB | Scopus | University participating in the IDUB national program | 1 = IDUB, 0 = non-IDUB |

**Table 5** (continued)

| Pretty term | Variable in the survey | Source | Definition | Coding method |
| --- | --- | --- | --- | --- |
| Age | q39_1 | Survey | Please indicate your year of birth | Age = 2023 − q39_1 |
| Father’s education | q45 | Survey | Father’s education | q45 = "higher education" or "PhD" |
| Salary too low | q15_6 | Survey | How do you assess the direction of changes in Polish higher education in terms of the level of salaries? | q15_6 = 1 or q15_6 = 2; from 1 = “very low” to 5 = “very high” |
| No. of publications | n_all | Scopus | Total number of publications | Continuous count |
| Male × no. of publications | q38 + n_all | Survey + Scopus | Interaction between gender and total number of publications | Product term: Male × n_all |

were observed: Expectations among male top expected-salary academics are on average about 20% higher than those among female top expected-salary academics.

In the most frequently studied cases in the literature i.e. scientists publishing in business, management, and accounting BUS ($N=472$) and economics, econometrics, and finance ECON ($N=107$, Bian et al., 2024; O’Keefe & Wang 2013; Ransom et al., 2022), our analyses show no statistically significant differences between men and women regarding financial expectations for top expected-salary academics (REI for men: 0.99 for BUS and 1.02 for ECON) and marginal differences for members of the two disciplines (REI for men: 1.05 for BUS and 1.00 for ECON).

The lack of differences is intriguing in the context of the traditional literature in which the gender pay gap in economics and related disciplines is emphasized. However, we studied gender differences in pay expectations (through the expected salary concept) rather than actual gender pay gaps.

In contrast, the REI for all scientists shows that men always expect equal or greater salaries than women—on average, 10–20% greater than the overall median, and this index is stable across most domains. The only value that relatively clearly appears above the average level is COMP, where men report expectations 39% higher than those of women.

Men have higher financial expectations than women for all age groups (by 6–15%; by 24% for the age group 70 years and above), for almost all academic positions (by 3–15%, and no difference for assistant professors), and for all disciplines (except ECON, where no differences were noted), but statistically significant differences are small.

Female top performers have lower financial expectations than male top performers. Female internationalists in research have lower financial expectations than male internationalists in research. In the two disciplines heavily quantitatively dominated by men (MATH and COMP), men clearly differ in terms of financial expectations from women (indicating expected salaries higher by 39 and 20%, respectively), while in the other two from the same cluster (PHYS and ENG), the differences are marginal (at the 3–4% level). The difference between the two clusters of disciplines (MATH and COMP vs. PHYS and ENG) are hard to explain, given previous research in which the four disciplines often follow similar trends (e.g., gender representation changing over time; Kwiek & Szymula, 2023; and gender differences in attrition in science; Kwiek & Szymula, 2025; both based on micro-level data from 38 OECD countries).

In this study, more broadly, we tested the potential inherent in the survey study design in which deterministic linkage of survey data with other, external data sources was envisaged in advance (here: individual-level Scopus data). Deterministic record linkage enabled some of the variables describing each of the 10,788 scientists and scholars to come from the survey study and others to come from the bibliometric study.

Future research should examine whether higher salary expectations are associated with different salary negotiation behaviors, career planning, and actual salaries. While it is perfectly possible to study the links between salary expectations and different publishing behaviors, including high research productivity and high international research collaboration, to study negotiations and career planning, a different dataset is required. The most suitable approach would be to use semi-structured interviews with men and women scientists. Regarding actual salaries, they are related to national salary brackets and therefore cannot be meaningfully linked to salary expectations. Poland was an interesting case because salary expectations cannot be meet in a system with unchangeable salary levels for major academic positions.

We believe that such augmented surveys of the science profession—with systematic data linkage envisaged in advance and performed large-scale—can radically increase the range of questions asked of science and scientists in the future. The power of augmented survey designs is clearly higher than that of bibliometric study designs and survey study designs separately, opening new opportunities to explore the science profession with more granularity and in wider contexts than ever before.

**Acknowledgements** We are grateful to Dr. Lukasz Szymula for his support in Scopus data collection and to Dr. Marcin Byczynski for his support in survey execution. We gratefully acknowledge the assistance of the International Center for the Studies of Research (ICSR) Lab, with particular gratitude to Kristy James and Alick Bird.

**Funding** The funding was provided by Ministerstwo Edukacji i Nauki, NdS-II/SP/0010/2023/01, Marek Kwiek.

## Declarations

**Conflict of interest** The authors report there are no competing interests to declare.

## References

Amanatullah, E. T., & Morris, M. W. (2010). Negotiating gender roles: Gender differences in assertive negotiating are mediated by women’s fear of backlash and attenuated when negotiating on behalf of others. *Journal of Personality and Social Psychology, 98*(2), 256–267. https://doi.org/10.1037/a0017094

Amanatullah, E. T., & Tinsley, C. H. (2013). Punishing female negotiators for asserting too much…or not enough: Exploring why advocacy moderates backlash against assertive female negotiators. *Organizational Behavior and Human Decision Processes, 120*(1), 110–122. https://doi.org/10.1016/j.obhdp.2012.03.006

Asthana, S., & Balsam, S. (2017). The rewards for publishing in accounting in the USA. *International Journal of Accounting, Auditing and Performance Evaluation, 13*(1), 65–98.

Balkin, D. B., & Gomez-Mejia, L. R. (2002). Explaining the gender effects on faculty pay increases. *Group & Organization Management., 27*(3), 352–373.

Bertrand, M., Goldin, C., & Katz, L. F. (2010). Dynamics of the gender gap for young professionals in the financial and corporate sectors. *American Economic Journal: Applied Economics, 2*(3), 228–255.

Bian, Y., Kong, W., & Zhang, Q. (2024). Salary inequality in young professors: Evidence from public U.S. economic department. *Applied Economics, 57*, 402–424.

Bowles, H. R., & Babcock, L. (2013). How can women escape the compensation negotiation Dilemma? Relational accounts are one answer. *Psychology of Women Quarterly, 37*(1), 80–96.

Bowles, H. R., Babcock, L., & Lai, L. (2007). Social incentives for gender differences in the propensity to initiate negotiations: Sometimes it does hurt to ask. *Organizational Behavior and Human Decision Processes, 103*(1), 84–103. https://doi.org/10.1016/j.obhdp.2006.09.001

Bryman, A. (2012). *Social research methods* (4th ed). Oxford University Press.

Buckman, D. G., & Jackson, T. E. (2021). Addressing the gender pay gap: The influence of female and male dominant disciplines on gender pay equity. *Journal of Education Finance, 47*(1), 71–91.

Civera, A., Lehmann, E., Meoli, M., Paleari, S., & Brioschi, M. S. (2024). How to protect the taste for science? Working conditions in european higher education systems. *Higher Education Quarterly, 79*, e12591. https://doi.org/10.1111/hequ.12591

Claypool, V. H., Janssen, B. D., Kim, D., & Mitchell, S. M. (2017). Determinants of salary dispersion among political science faculty: The differential effects of where you work (institutional characteristics) and what you do (negotiate and publish). *Political Science & Politics, 50*(1), 146–156.

Cruz-Castro, L., & Sanz-Menéndes, L. (2010). Mobility versus job stability: Assessing tenure and productivity outcomes. *Research Policy, 39*(1), 27–38.

Das, M., & Emery, T. (2023). Digital technologies and the future of social surveys. In J. Skopek (Ed.), *Research handbook on digital sociology* (pp. 87–100). Edward Elgar.

Filippin, A., & Ichino, A. (2005). Gender wage gap in expectations and realizations. *Labour Economics, 12*(1), 125–145.

Gomez-Mejia, L. R., & Balkin, D. B. (1992). Determinants of faculty pay: An agency theory perspective. *Academy of Management Journal, 35*(5), 921–955.

Gomez-Mejia, L. R., Berrone, P., & Franco-Santos, M. (2010). *Compensation and organizational performance: Theory, research, and practice*. M.E. Sharpe.

Hibberts, M., Burke Johnson, R., & Hudson, K. (2012). Common survey sampling techniques. In L. Gideon (Ed.), *Handbook of survey methodology for the social sciences* (pp. 53–74). Springer New York.

Johnson, J. A., & Taylor, B. J. (2019). Academic capitalism and the faculty salary gap. *Innovative Higher Education, 44*, 21–35.

Kiessling, L., Pinger, P., Seegers, P., & Bergerhoff, J. (2024). Gender differences in wage expectations and negotiation. *Labour Economics, 87*, Article 102505.

Kim, M., Chen, J. J., & Weinberg, B. A. (2023). Gender pay gaps in economics: A deeper look at institutional factors. *Agricultural Economics, 54*, 471–486.

Koenker, R. (2005). *Quantile regression*. Cambridge University Press.

Koenker, R., & Bassett, G. (1978). Regression quantiles. *Econometrica, 46*(1), 33–50.

Kwiek, M. (2018). Academic top earners. Research productivity, prestige generation and salary patterns in European universities. *Science and Public Policy, 45*(1), 1–13. https://doi.org/10.1093/scipol/scx020

Kwiek, M., & Roszka, W. (2021). Gender-based homophily in research: A large-scale study of man-woman collaboration. *Journal of Informetrics, 15*(3), 1–26. https://doi.org/10.1016/j.joi.2021.101171

Kwiek, M., & Roszka, W. (2022). Are female scientists less inclined to publish alone? The gender solo research gap. *Scientometrics, 127*, 1697–1735. https://doi.org/10.1007/s11192-022-04308-7

Kwiek, M., & Szymula, Ł. (2023). Young male and female scientists: A quantitative exploratory study of the changing demographics of the global scientific workforce. *Quantitative Science Studies, 4*(4), 902–937. https://doi.org/10.1162/qss_a_00276

Kwiek, M., Horta, H., & Powell, J. J. W. (2024). Using large-scale bibliometric data in higher education research: Methodological implications from three studies. Higher Education Quarterly, *78*(4), e12512. https://doi.org/10.1111/hequ.12512

Kwiek, M., & Roszka, W. (2024a). Once highly productive, forever highly productive? Full professors’ research productivity from a longitudinal perspective. *Higher Education, 87*, 519–549. https://doi.org/10.1007/s10734-023-01022-y

Kwiek, M., & Roszka, W. (2024b). Top research performance in Poland over three decades: A multidimensional micro-data approach. *Journal of Informetrics, 18*(4), 1–16. https://doi.org/10.1016/j.joi.2024.101595

Kwiek, M., & Szymula, Ł. (2025). Quantifying attrition in science: A cohort-based, longitudinal study of scientists in 38 OECD countries. *Higher Education. 89, 1465–1493.* https://doi.org/10.1007/s10734-024-01284-0

Kwiek, M., Roszka, W. (2025a). Salary Expectations in Academia: A Large-Scale Study of Gender Differences. Preprint available from OSF: https://osf.io/preprints/socarxiv/fh6s4_v1

Kwiek, M., & Roszka, W. (2025b). Are scientists changing their research productivity classes when they move up the academic ladder? Innovative Higher Education, *50*, 329–367. https://doi.org/10.1007/s10755-024-09735-3

Laffont, J. J., & Martimort, D. (2002). *The theory of incentives: The principal-agent model*. Princeton University Press.

Leibbrandt, A., & List, J. A. (2015). Do women avoid salary negotiations? Evidence from a large-scale natural field experiment. *Management Science, 61*(9), 2016–2024. https://doi.org/10.1287/mnsc.2014.1994

Melguizo, T., & Strober, M. H. (2007). Faculty salaries and the maximization of prestige. *Research in Higher Education, 48*(6), 633–668.

Niederle, M., & Vesterlund, L. (2008). Gender differences in competition. *Negotiation Journal, 24*(4), 447–463.

O’Keefe, S., & Wang, T. C. (2013). Publishing pays: Economists’ salaries reflect productivity. *Social Science Journal, 50*(1), 45–54.

O’Meara, K., Bennett, J. C., & Niehaus, E. (2016). Left unsaid: The role of work expectations and psychological contracts in faculty careers and departure. *Review of Higher Education, 39*(2), 269–297.

Olson, J. A. (1999). Linkages with data from social security administrative records in health and retirement study. *Social Security Bulletin., 62*(2), 73–85.

Ransom, M. R., Hilmer, M. J., & Hilmer, C. E. (2022). Meritocracy in academic labor markets: A comparison of three fields. *The Journal of Economic Inequality, 20*, 465–481.

Roach, M., & Sauermann, H. (2010). A taste for science? PhD scientists’ academic orientation and self-selection into research careers in industry. *Research Policy, 39*, 422–434.

Roussille, N. (2024a). The role of the ask gap in gender pay inequality. *The Quarterly Journal of Economics, 139*(3), 1557–1610.

Roussille, N. (2024b). The role of the ask gap in gender pay inequality. *The Quarterly Journal of Economics, 139*(3), 1557–1610. https://doi.org/10.1093/qje/qjae004

Salganik, M. J. (2018). Bit by bit: Social research in the digital age. Princeton University Press.

Sakshaug, J. W., & Kreuter, F. (2012). Assessing the magnitude of non-consent biases in linked survey and administrative data. *Survey Research Methods, 6*(2), 113–122.

Samaniego, C., Lindner, P., Kazmi, M. A., Dirr, B. A., Kong, D. T., Jeff-Eke, E., & Spitzmueller, C. (2023). Higher research productivity more pay? Gender pay-for-productivity inequity across disciplines. *Scientometrics, 128*, 1395–1407.

Säve-Söderbergh, J. (2019a). Gender gaps in salary negotiations: Salary requests and starting salaries in the field. *Journal of Economic Behavior & Organization, 161*, 35–51.

Säve-Söderbergh, J. (2019b). Gender gaps in salary negotiations: Salary requests and starting salaries in the field. *Journal of Economic Behavior & Organization, 161*, 35–51. https://doi.org/10.1016/j.jebo.2019.01.019

Sen, A., Ariizumi, H., & DeSousa, N. (2014). Evaluating the relationship between pay and research productivity: Panel data evidence from Ontario universities. *Canadian Public Policy, 40*(1), 1–14.

Small, D. A., Gelfand, M., Babcock, L., & Gettman, H. (2007). Who goes to the bargaining table? The influence of gender and framing on the initiation of negotiation. *Journal of Personality and Social Psychology, 93*(4), 600–613. https://doi.org/10.1037/0022-3514.93.4.600

Spoon, K., LaBerge, N., Wapman, K. H., Zhang, S., Morgan, A. C., Galesic, M., Fosdick, B. K., Larremore, D. B., & Clauset, A. (2023). Gender and retention patterns among U.S. faculty. Science Advances, 9, Article eadi2205. https://doi.org/10.1126/sciadv.adi2205

Stephan, P. E. (2010). The economics of science - funding for research. international centre for economic research working paper, 12.

Stoop, I. (2012). Unit non-response due to refusal. In L. Gideon (Ed.), *Handbook of survey methodology for the social sciences* (pp. 121–147). Springer New York.

Sugimoto, C., & Larivière, V. (2023). *Equity for women in science: Dismantling systemic barriers to advancement*. Harvard University Press.

Toutkoushian, R. K., & Paulsen, M. B. (2016). *Economics of higher education. Background, concepts, and applications*. Springer.

Wallgren, A., & Wallgren, B. (2014). *Register-based statistics. Statistical methods for administrative data*. Wiley.

Ward, M. E., & Sloane, P. J. (2000). Non-pecuniary advantages versus pecuniary disadvantages; job satisfaction among male and female academics in Scottish universities. *Scottish Journal of Political Economy, 47*(3), 273–303.